\documentclass[10pt,twocolumn,letterpaper]{article}

\usepackage[pagenumbers]{cvpr}

\usepackage{booktabs}
\usepackage{xspace}
\usepackage{amsmath,amssymb}
\newcommand{\method}{EnergyDance\xspace}
\usepackage{graphicx}
\usepackage{amsthm}

\usepackage{tikz}
\usetikzlibrary{positioning,arrows.meta,fit,calc,backgrounds,shapes.geometric}

\definecolor{cvprblue}{rgb}{0.21,0.49,0.74}
\usepackage[pagebackref,breaklinks,colorlinks,allcolors=cvprblue]{hyperref}

\def\confName{CVPR}
\def\confYear{2027}

\title{Plan, Then Dance: Editable Energy Allocation for Music-Driven Dance Generation}

\author{
Yangyang Cai$^{1}$\quad
Yifei Zhu$^{1}$\quad
Mingyi Shi$^{2}$\quad
Miao Cheng$^{1}$\quad
Taku Komura$^{2}$\quad
Yoshifumi Kitamura$^{1}$\\[0.6em]
$^{1}$Tohoku University\quad
$^{2}$The University of Hong Kong
}

\begin{document}
\maketitle
\begin{abstract}
A dance is shaped not only by its movements but also by how its energy is allocated over the body and over time.
Existing music-to-dance methods leave this allocation implicit, and users have no direct control over it.
Their dances carry less energy than real dance, distort its distribution across body parts and show little fluctuation within a song.
We present \method, which sets the allocation in an editable energy plan before generating the motion.
The plan gives the rotational energy of each joint over short temporal segments.
These energies add up to budgets for a body part, a passage or the whole dance.
Many movements can realise the same plan, so the choice of movement is left to the generator.
A unified Energy Planner samples the plan from the music or completes it from a user's coarse budgets.
A Plan-Modulated Generator is trained to realise the plan, while its differentiable Compatible-Root Layer keeps the root coordinated with the supporting feet.
On FineDance, \method more than halves the kinetic FID of the best baseline.
Its dances reach 90\% of the positional energy of real dance, against at most 79\% for three recent baselines.
The within-song fluctuation of this energy is also closer to that of real dance.
Users can also edit the plan over time and by body part, and the generated motion follows these edits.
\end{abstract}

\section{Introduction}
\label{sec:intro}

\begin{figure}[t]
\centering
\includegraphics[width=\columnwidth]{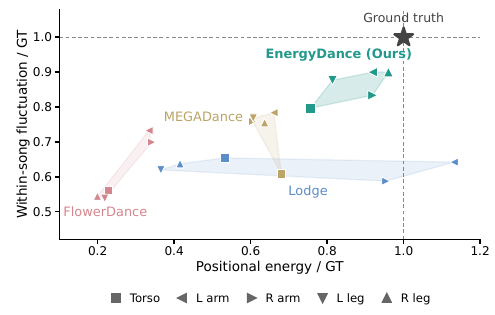}
\caption{\textbf{Current dance generators move too little, distort the distribution of energy over the body, and vary it too little.} Each point is one body part of one method. Its position gives the positional energy and the within-song fluctuation relative to real dance (ground truth, star) on FineDance.}
\label{fig:teaser}
\end{figure}

When choreographing a dance, one has to consider both the movements and how much energy to put into them.
The same music can be danced with little energy or with a lot, carried by the arms or by the legs, built up over a passage or held back.
A choreographer can ask for more energy in the arms, the same in the legs or less in one passage, without specifying a single pose.
Besides choosing the movements, a dance generator therefore has to decide \emph{when, where in the body and how much} to move.
We call this decision the \emph{energy allocation}.

Music-driven dance generation has advanced rapidly, from cross-modal transformers~\cite{li2021ai} and choreographic memories~\cite{siyao2022bailando} to diffusion models~\cite{tseng2023edge,li2024lodge}.
Beat alignment~\cite{fan2025align}, genre awareness~\cite{yang2025megadance} and efficiency~\cite{yang2025flowerdance} have also improved steadily.
However, none of these methods explicitly plans or controls the allocation of energy over the body and over time.
The music informs this allocation but does not fix it, and existing generators settle it only implicitly, together with the movements.
In practice, the resulting allocation differs markedly from that of real dance.
On FineDance~\cite{li2023finedance}, the generators we evaluated reach only 0.29--0.79 of the \emph{positional energy} of real dance, a measure of joint speed in space, and distort its distribution across body parts.
Their \emph{within-song fluctuation}, a measure of how much the energy rises and falls within a song, is only 0.58--0.69 of that of real dance (\cref{fig:teaser}).
Nor can the allocation be controlled directly.
A larger weight of classifier-free guidance (CFG)~\cite{ho2022classifier} raises the energy of the whole body at once and adds foot skating, while joint or keyframe constraints~\cite{tseng2023edge} require the user to decide the movements in advance.
Neither can express a request such as more energy in the arms or less in one passage.

Energy is an important part of expression in dance, but existing generators model it only implicitly.
We therefore make the energy allocation an explicit decision, taken before the movements are generated.
We represent the allocation as a joint-level \emph{energy plan}, computed from the motion data without annotation.
It gives the \emph{rotational energy} of each joint over short temporal segments, a measure of how fast the joint rotates.
These energies add up to budgets for a body part, a passage or the whole dance, so a single plan can carry requests at any of these scales.
The same energy can be realised by many poses, directions and combinations of joints, so the plan constrains how much the body moves and leaves the choice of movement to the generator.
The music admits more than one allocation, so we sample a concrete plan from it, which a user can also edit.

\begin{figure*}[t]
\centering
\resizebox{\textwidth}{!}{\input{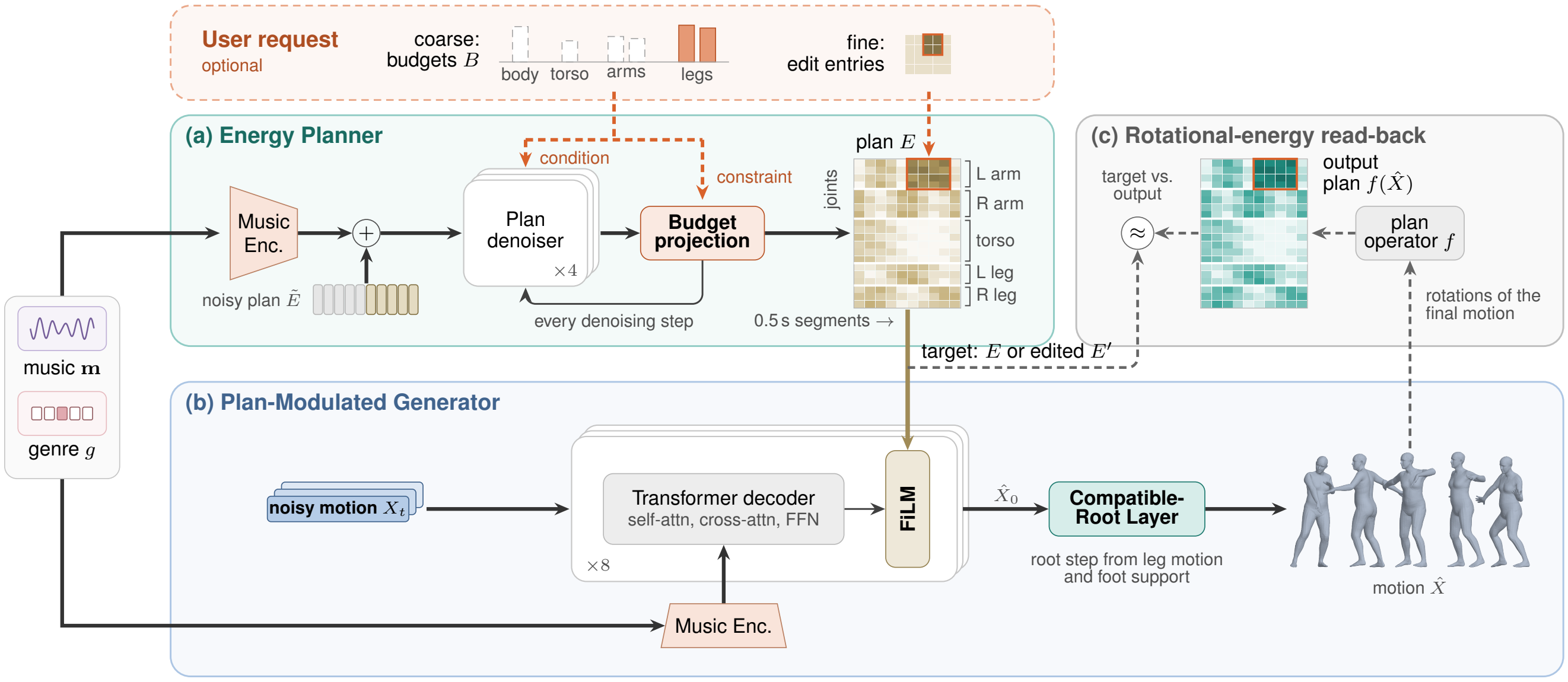}}
\caption{\textbf{Overview of \method.} (a) The planner samples an energy plan from the music or completes it from coarse budgets. (b) The generator realises the plan and keeps the root coordinated with the legs. (c) The output plan is computed from the final motion and compared with the target plan.}
\label{fig:overview}
\end{figure*}

Building on this idea, we propose \method (\cref{fig:overview}), which consists of a unified \emph{Energy Planner} and a \emph{Plan-Modulated Generator}.
The planner samples a complete plan from the music and the genre, or generates a joint-level plan that also meets coarse budgets for the whole body or body parts.
For finer control, users can edit the plan entries directly, down to a single joint.
The generator then synthesises the motion from the music and the plan, and is trained to follow the plan.
The plan does not determine the root translation, and a root that disagrees with the legs makes a supporting foot skate.
The generator therefore includes a differentiable \emph{Compatible-Root Layer}, which adjusts the horizontal root motion from the leg motion and the estimated foot support.
This layer leaves the predicted rotations and their rotational energy unchanged, and the generator is trained through it.

On FineDance, \method more than halves the kinetic FID of the best baseline, from 29.73 to 12.35.
Its dances reach 0.90 of the positional energy of real dance and 0.82 of its within-song fluctuation.
Users can also edit the plan by body part and over time, and the generated motion follows these edits.

Our contributions are summarised as follows:
\begin{itemize}
\item We introduce the joint-level energy plan, which makes the energy allocation a decision that can be sampled, edited and checked on the generated motion.
\item We propose a unified Energy Planner, which samples complete plans from the music and the genre or turns coarse budgets, even for a single passage, into joint-level plans.
\item We propose a Plan-Modulated Generator with a differentiable Compatible-Root Layer. The generator realises both sampled and edited plans, while the layer coordinates root and leg motion.
\end{itemize}

\section{Related Work}
\label{sec:related}
\paragraph{Music-driven dance generation.}
Music-to-dance generation has progressed from recurrent and adversarial sequence models~\cite{lee2019dancing} to cross-modal transformers~\cite{li2021ai,li2022danceformer,kim2022brand} and discrete choreographic memories~\cite{siyao2022bailando,siyao2023bailandopp}.
Continuous generative models address motion quality and long sequences.
EDGE~\cite{tseng2023edge} denoises music-conditioned rotation windows and joins them across a song.
DiffDance~\cite{qi2023diffdance} uses cascaded diffusion, and Lodge~\cite{li2024lodge} first plans sparse key motions with high kinematic energy and then fills in the detail.
MEGADance~\cite{yang2025megadance} combines motion quantisation with genre-aware experts, while FlowerDance~\cite{yang2025flowerdance} targets efficient generation through MeanFlow and physical consistency.
Other work focuses on rhythm alignment~\cite{fan2025align,huang2024beat} and hand--body coordination~\cite{li2025music}.
Unlike Lodge's key motions, our plan specifies how much each joint moves rather than the movements themselves.

\paragraph{Controllable and editable generation.}
Dance generators can be controlled through genre labels~\cite{liu2026gcdance}, style prompts with spatial masks~\cite{wang2026controllable}, and keyframes and beats~\cite{huang2024beat}.
Other controls include joint and temporal constraints~\cite{tseng2023edge}, pose constraints and body-part modification~\cite{shah2025walk}, and iterative text instructions~\cite{zhang2025danceeditor}.
In general motion synthesis, spatial guidance places chosen joints on given trajectories~\cite{karunratanakul2023guided,xie2024omnicontrol}, while attention editing strengthens or weakens the action named by a word~\cite{chen2024pay}.
These controls specify positions, poses or semantics rather than how much each body part moves over time.
A larger CFG weight~\cite{ho2022classifier} can make the body move more, but it acts on the whole sample at once.

\paragraph{Energy as a user-facing quantity.}
Some interactive dance systems already let users make energy-related choices.
ARDance~\cite{tang2026ardance} combines captured segments to meet user-defined physical and cognitive intensities.
CustomDance~\cite{tang2026customdance} retrieves dance phrases using body-part intensity controls, and fills the gaps between them with a music-conditioned diffusion model.
In both systems, these controls guide the selection of existing segments.
Generative approaches influence expressiveness through frequency and style cues~\cite{huang2024enhancing} or learned rewards~\cite{wang2024explore}.
We instead plan the rotational energy of each joint over time and generate motion to follow this plan.

\section{Method}
\label{sec:method}

\subsection{Energy as a planning interface}
\label{sec:factor}
\paragraph{Motion variables.}
\label{sec:repr}
For each frame, a 5\,s window at 30\,fps contains 22 local SMPL~\cite{loper2023smpl} rotations in 6D~\cite{zhou2019continuity}, root translation and four foot-contact channels, normalised as in EDGE~\cite{tseng2023edge}.
The generator uses this representation, and the energy plan is computed from its rotations.

\paragraph{Joint-level energy plan.}
\label{sec:plan}
For each joint $j$, we split the local rotation $R_j$ into a slow reference posture $P_j$ and a dynamic part $\mathbf d_j$:
\begin{equation}
P_j=\mathrm{GS}(G_{30}*\mathbf x_j^{6D}),\quad
\mathbf d_j=\mathrm{Log}(P_j^\top R_j),
\label{eq:split}
\end{equation}
where $\mathbf x_j^{6D}$ is the 6D form of $R_j$, $G_\sigma$ is a temporal Gaussian filter with a standard deviation of $\sigma$ frames, GS denotes Gram--Schmidt orthonormalisation, and Log maps a rotation to its rotation vector.
We smooth the time derivative of $\mathbf d_j$ to obtain the dynamic rate $\mathbf u_j=G_{1.5}*\dot{\mathbf d}_j$ in rad/s.
The log rotational energy of segment $k$, which has $S=15$ frames, is
\begin{equation}
E_{k,j}=\log\left(S^{-1}\sum_{t\in k}\|\mathbf u_j(t)\|^2+\epsilon\right),
\quad\epsilon=10^{-4}.
\label{eq:plan}
\end{equation}
We use the 20 joints with nontrivial rotations, including the pelvis, which carries the global orientation, and excluding the toes.
For a window with motion $X$, this yields a $10\times20$ plan $E=f(X)$ with entries $E_{k,j}$, where $f$ is the plan operator.
Rotational energy is a kinematic quantity that weights every joint equally and involves no masses or inertia.
The segment length of 0.5\,s matches the median beat interval of the FineDance music.
The plan does not fix the posture, direction or phase of a movement, or the root translation.
These are left to the generator.

\paragraph{Budgets and edits.}
Rotational energies add up on a linear scale.
The log budget of joint group $G$ in segment $k$ is
\begin{equation}
B_{k,G}=\log\left(\sum_{j\in G}(e^{E_{k,j}}-\epsilon)+\epsilon\right).
\label{eq:budget}
\end{equation}
The six groups are the whole body, the torso with the pelvis and head, and each arm and leg.
The budgets of a sampled plan are its default budgets.
To edit one passage, i.e.\ a run of consecutive segments, we change the budgets only there and keep the default budgets elsewhere.
A budget request leaves the allocation within a group open, while a plan edit directly changes plan entries.

\paragraph{Planning and realisation.}
Let $c=(\mathbf m,g)$ denote the music and genre.
The distribution of a motion $X$ can be decomposed through its energy plan $E=f(X)$ as
\begin{equation}
p(X\mid c)=\int p(X\mid E,c)\,p(E\mid c)\,dE.
\label{eq:factorisation}
\end{equation}
The planner models $p(E\mid c)$, and the generator models $p(X\mid E,c)$ (\cref{fig:overview}).
Both are diffusion models that predict the clean sample, trained with plans computed from the ground truth (GT plans).
At inference, the generator accepts plans sampled with or without a budget request, as well as edited plans $E'$.
The output plan $f(\hat X)$ is computed from the generated motion $\hat X$ and shows how well the plan is realised.

\subsection{Unified Energy Planner}
\label{sec:planner}
The planner fills in what the input leaves open.
It samples a complete joint-level plan from the music and genre, which also meets any requested whole-body or part budgets where feasible.
Availability masks mark which plan entries and budgets are given.
Plan edits are applied to a sampled plan, and the edited plan is passed directly to the generator.

\paragraph{Learning one completion model.}
A transformer denoiser with four 256-dimensional layers operates on the $10\times20$ plan of a window.
Frame-aligned music and genre are encoded by two further transformer layers and pooled into one token per segment.
This token is combined with the noisy plan, the given entries and budgets with their masks, the segment position and the diffusion time.
During training, the conditions are randomly drawn from the GT plan, and the first half of the window is given as history with probability 0.5.
Over the whole window, a random set of joints is given with probability 0.2, each joint then selected with probability 0.3, and each group budget is given independently with probability 0.3.
The loss is the mean squared error of the predicted clean plan over the entries that are not given, so one model learns to sample complete plans and to complete plans under different budget requests.

\paragraph{Budget-constrained sampling.}
At each denoising step, the clean-plan estimate is projected onto the given entries and budgets.
Given entries are copied, and their rotational energy is subtracted from the budget of their group.
The other joints of the group are then scaled by a common factor to meet the rest.
Part budgets are met first, and a whole-body budget is then met by the parts without their own budget.
Each window reuses the last five segments of the previous one as its history, so each segment has one set of plan values across the song.

\begin{table*}[t]
\caption{Quantitative comparison on the FineDance dataset.}
\label{tab:main}
\centering
\small
\setlength{\tabcolsep}{10pt}
\begin{tabular}{l cccccc}
\toprule
Method & FID$_k\!\downarrow$ & FID$_g\!\downarrow$ & FSR$\downarrow$ & Div$_k$ & Div$_g$ & BAS$\uparrow$ \\
\midrule
Ground Truth & -- & -- & 0.062 & 9.94 & 7.54 & 0.201 \\
\midrule
FACT~\cite{li2021ai} & 113.38 & 97.05 & 0.284 & 3.36 & 6.37 & 0.183 \\
MNET~\cite{kim2022brand} & 104.71 & 90.31 & 0.394 & 3.12 & 6.14 & 0.186 \\
Bailando~\cite{siyao2022bailando} & 82.81 & 28.17 & 0.188 & 7.74 & 6.25 & 0.202 \\
EDGE~\cite{tseng2023edge} & 94.34 & 50.38 & 0.200 & 8.13 & 6.45 & 0.212 \\
FineNet~\cite{li2023finedance} & 65.15 & 23.81 & 0.192 & 5.84 & 5.19 & 0.219 \\
Lodge~\cite{li2024lodge} & 50.00 & 35.52 & \textbf{0.028} & 5.67 & 4.96 & \underline{0.226} \\
MEGADance~\cite{yang2025megadance} & 50.00 & \underline{13.02} & 0.243 & 6.23 & 6.27 & \underline{0.226} \\
FlowerDance~\cite{yang2025flowerdance} & \underline{29.73} & 19.59 & 0.147 & \underline{8.42} & \underline{7.18} & \textbf{0.232} \\
\midrule
\method (ours) & \textbf{12.35} & \textbf{12.06} & \underline{0.084} & \textbf{9.97} & \textbf{7.30} & 0.217 \\
\bottomrule
\end{tabular}
\end{table*}

\subsection{Plan-Modulated Generator}
\label{sec:generator}
Joint rotations can reinforce or cancel each other along the body, so the plan alone does not determine how the body moves in space.
We therefore train the generator both to follow the plan and to match the real motion in world space, and couple the root translation to the supporting legs.

\paragraph{Plan-conditioned synthesis.}
We use a transformer decoder~\cite{tseng2023edge} with music cross-attention.
The normalised plan $\bar E$ is accompanied by a flag $b$, which is 1 when the plan is given and 0 when it is dropped, with probability 0.1 in training.
At frame $t$ in segment $k(t)$, two zero-initialised paths inject the plan:
\begin{equation}
\begin{aligned}
\mathbf h_t^0&\mathrel{+}=W_E[b\bar E_{k(t)},b],\\
\mathbf c_t&\mathrel{+}=\mathrm{MLP}_E([b\bar E_{k(t)},b]).
\end{aligned}
\label{eq:planin}
\end{equation}
Here $\mathbf h_t^0$ is the motion token, and $\mathbf c_t$ is the conditioning vector that drives each layer's FiLM~\cite{perez2018film} scale and shift.
Genre has a separate conditioning path, and the plan is available at every denoising step.

We train with motion reconstruction, velocity, world-space FK position and velocity, and stationary-foot losses, together with a Plan-Following Objective,
\begin{equation}
\mathcal L_{\rm follow}=\|f_6(\hat X)-f_6(X)\|_2^2,
\label{eq:follow}
\end{equation}
where $f_6$ is the plan operator with an additional low-pass filter on $\mathbf d$ that passes everything below 5\,Hz and nothing above 7\,Hz, to avoid following the plan through high-frequency jitter.
It is applied only when the GT plan is given and in the 300 least noisy of the 1000 diffusion steps, where the predicted motion is more resolved.
The decoded prediction includes the Compatible-Root Layer below, so all world-space losses see coordinated motion.

\paragraph{Compatible-Root Layer.}
\label{sec:compat}
A supporting foot stays still only if the root motion compensates for the leg motion.
For each foot point $p$ (the ankles and toes), let $\Delta\mathbf q_p$ be its horizontal step under the predicted rotations with the root fixed, and let $\hat{\mathbf v}$ be the predicted horizontal root step.
The support weight $w_p$ is close to one for slow points near the floor.
It falls to zero as the speed rises from 0.25 to 0.5\,m/s or as the point leaves the floor.
With $W=\sum_p w_p$ and $\alpha=1-\prod_p(1-w_p)$, the layer keeps the support points as still as possible, and keeps the predicted step when support is weak:
\begin{equation}
\begin{aligned}
\mathbf{v}^*=\arg\min_{\mathbf{v}}\;&
\frac{\alpha}{W}\sum_p w_p\|\mathbf{v}+\Delta\mathbf{q}_p\|^2\\
&+(1-\alpha)\|\mathbf{v}-\hat{\mathbf{v}}\|^2\\
=\;&-\alpha\frac{\sum_p w_p\Delta\mathbf{q}_p}{W}+(1-\alpha)\hat{\mathbf{v}},
\end{aligned}
\label{eq:compat}
\end{equation}

When $W=0$, we keep $\hat{\mathbf v}$.
The layer changes only the horizontal root translation, so the rotations and their rotational energy are unchanged.
We apply it twice, so feet slowed by the first pass can be supported in the second.
The layer is used in both training and inference.
Gradients reach the leg rotations through $\Delta\mathbf q_p$, but not through the support weights.

\paragraph{Whole-song generation.}
The generator uses overlapping 5\,s windows with a 2.5\,s hop, all conditioned on the same song-level plan.
After each denoising step, the second half of a window is copied to the first half of the next, as in EDGE~\cite{tseng2023edge}.
The final windows are blended with linear cross-fading for the root and spherical interpolation for the rotations.

\section{Experiments}
\label{sec:experiments}
\subsection{Setup}
\label{sec:setup}
We evaluate on the test sets of two public datasets, following prior dance-generation comparisons~\cite{li2024lodge,yang2025flowerdance}.
FineDance~\cite{li2023finedance} contains 7.7 hours of optical motion capture at 30\,fps in 16 genres.
AIST++~\cite{li2021ai} contains 5.2 hours of street dance at 60\,fps in 10 genres.
We report the Fr\'echet Inception Distance (FID) and diversity (Div) in kinetic ($k$) and geometric ($g$) feature spaces~\cite{li2021ai,siyao2022bailando}.
FID measures motion quality, and Div is best when closest to the ground truth (GT).
Physical plausibility is measured by the foot-skating ratio (FSR)~\cite{li2024lodge}, and music--motion synchronisation by the beat alignment score (BAS)~\cite{li2021ai}.
All comparisons with GT and with other methods are made on joint positions.
Positional energy is the squared root-relative velocity of 22 body joints at 30\,fps.
Within-song fluctuation is the standard deviation of log power over 4\,s analysis windows, averaged over songs and divided by that of GT.
This power is computed in a facing frame without the pelvis yaw, after the mean velocity of each window is removed.
Plan following and edits are instead read out as the rotational energy of the final motion, the quantity that the plan specifies.
The planner and the generator both sample with 50 DDIM steps~\cite{song2020denoising}.
By default, the generator uses CFG on the music with weight $w=1$, which rises linearly from 0 over the first half of the steps.

\begin{figure*}[t]
\centering
\includegraphics[width=\textwidth]{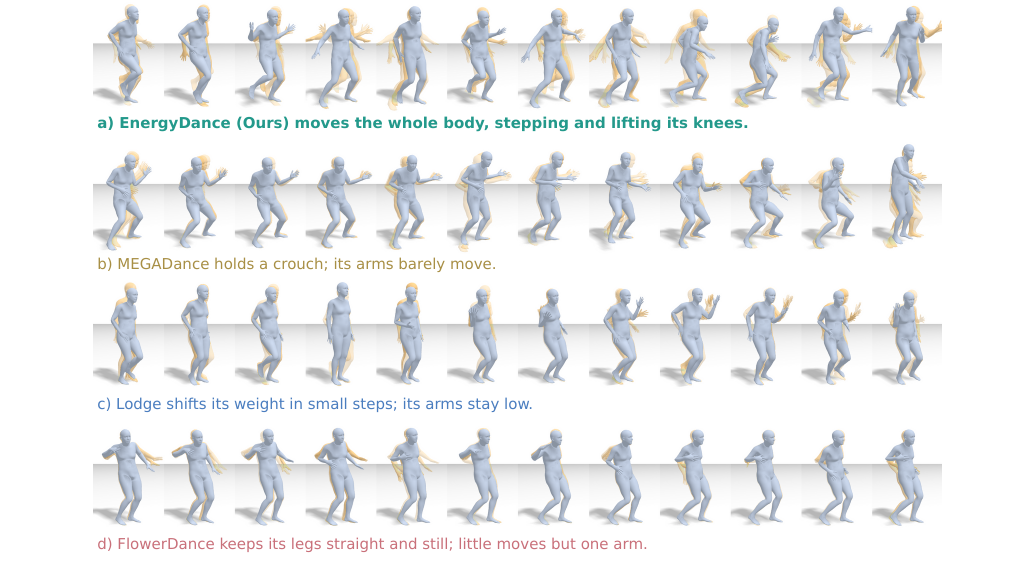}
\caption{\textbf{Qualitative comparison on the same music passage.} Orange: traces of the preceding 0.3\,s of motion.}
\label{fig:legs}
\end{figure*}

\subsection{Default generation}

\begin{table}[!t]
\caption{Quantitative comparison on the AIST++ dataset.}
\label{tab:aist}
\centering
\small
\setlength{\tabcolsep}{4pt}
\resizebox{\columnwidth}{!}{\begin{tabular}{l ccccc}
\toprule
Method & FID$_k\!\downarrow$ & FID$_g\!\downarrow$ & Div$_k$ & Div$_g$ & BAS$\uparrow$ \\
\midrule
Ground Truth & -- & -- & 8.19 & 7.45 & 0.237 \\
\midrule
DanceNet~\cite{zhuang2022music2dance} & 69.18 & 25.49 & 2.86 & 2.85 & 0.143 \\
FACT~\cite{li2021ai} & 35.35 & 22.11 & 5.94 & 6.18 & 0.221 \\
Bailando~\cite{siyao2022bailando} & 28.16 & \textbf{9.62} & \underline{7.83} & 6.34 & 0.233 \\
EDGE~\cite{tseng2023edge} & 42.16 & 22.12 & 3.96 & 4.61 & 0.233 \\
Lodge~\cite{li2024lodge} & 37.09 & 18.79 & 5.58 & 4.85 & \underline{0.242} \\
FlowerDance~\cite{yang2025flowerdance} & \underline{20.50} & 15.75 & 6.95 & \underline{6.52} & 0.227 \\
\midrule
\method (ours) & \textbf{18.79} & \underline{14.10} & \textbf{7.93} & \textbf{6.56} & \textbf{0.251} \\
\bottomrule
\end{tabular}}
\end{table}
\begin{table}[!t]
\caption{Positional energy relative to GT on the FineDance dataset, for the whole body and per body part.}
\label{tab:energy}
\centering
\small
\setlength{\tabcolsep}{3pt}
\resizebox{\columnwidth}{!}{\begin{tabular}{l c ccccc}
\toprule
Method & Whole & Torso & L arm & R arm & L leg & R leg \\
\midrule
Lodge~\cite{li2024lodge} & 0.79 & 0.53 & 1.13 & 0.95 & 0.37 & 0.42 \\
MEGADance~\cite{yang2025megadance} & 0.63 & 0.68 & 0.66 & 0.61 & 0.61 & 0.64 \\
FlowerDance~\cite{yang2025flowerdance} & 0.29 & 0.23 & 0.33 & 0.34 & 0.22 & 0.20 \\
\method (ours) & \textbf{0.90} & \textbf{0.76} & \textbf{0.92} & 0.92 & \textbf{0.81} & \textbf{0.96} \\
\bottomrule
\end{tabular}}
\end{table}
\Cref{tab:main,tab:aist} compare default generation, i.e.\ without any user request.
On FineDance, \method has the lowest FIDs, with an FID$_k$ of 12.35 and an FID$_g$ of 12.06, and both of its diversities are closest to GT.
Its FSR is 0.084, while Lodge has lower FSR but substantially lower positional energy in the legs.
Its BAS is 0.217, between GT's 0.201 and the 0.226--0.232 of the three most recent baselines.
Participants prefer its match to the music over each of them (\cref{sec:user}).
On AIST++, \method has the lowest kinetic FID and the best BAS in the comparison, while Bailando retains the best geometric FID.
\Cref{fig:legs} compares the default generations on the same music passage.

\paragraph{Energy allocation.}
\label{sec:energy_eval}
\label{sec:motivation}
We compare each method with its matched GT on the FineDance test set.
\method reaches 0.90 of the GT positional energy, versus 0.29--0.79 for the baselines, with every part at 0.76 or above (\cref{tab:energy}).
Lodge moves its arms about as much as GT but its legs less than half as much, and FlowerDance is low in every part.
Within-song fluctuation reaches 0.82 overall and 0.80--0.90 per part, against 0.58--0.69 overall for the baselines (\cref{fig:teaser}).
CFG also raises energy, but not in the proportions of real dance.
On the plain baseline (first row of \cref{tab:ablation}), raising $w$ from 1 to 3 brings the legs to 1.06 of GT but the arms to 1.32.
FID$_g$ rises from 17.74 to 44.71, and FSR from 0.113 to 0.262.

\begin{table}[!t]
\caption{Ablation study on FineDance. \textit{infer.}: Compatible-Root Layer only at inference; \textit{pos.}: positional plan. Energy and Fluct.\ are relative to GT.}
\label{tab:ablation}
\centering\small\setlength{\tabcolsep}{2.2pt}
\resizebox{\columnwidth}{!}{\begin{tabular}{ccc ccccc}
\toprule
Plan & Follow & Root & FID$_k\downarrow$ & FID$_g\downarrow$ & FSR$\downarrow$ & Energy & Fluct.\\
\midrule
\multicolumn{8}{l}{\textit{Allocation and realisation}}\\
-- & -- & -- &29.71&17.74&0.113&0.62&0.70\\
-- & -- &$\checkmark$&24.08&13.32&0.091&0.64&0.64\\
$\checkmark$&--&$\checkmark$&17.59&10.74&0.070&0.66&0.80\\
--&$\checkmark$&$\checkmark$&23.50&13.41&0.097&0.74&0.69\\
$\checkmark$&$\checkmark$&$\checkmark$&12.35&12.06&0.084&0.90&0.82\\
\midrule
\multicolumn{8}{l}{\textit{Root coordination (full model above)}}\\
$\checkmark$&$\checkmark$&--&15.38&35.98&0.131&0.90&0.79\\
$\checkmark$&$\checkmark$&infer.&16.02&26.64&0.107&0.89&0.79\\
\midrule
\multicolumn{8}{l}{\textit{Plan representation}}\\
pos.&$\checkmark$&$\checkmark$&19.79&13.52&0.097&1.08&1.15\\
\bottomrule\end{tabular}}
\end{table}

\subsection{Energy allocation as a generation decision}
\label{sec:ablation}
\paragraph{Allocation and realisation.}
With the Compatible-Root Layer in both models, adding the plan changes the positional energy little (0.64 to 0.66).
It does, however, raise the within-song fluctuation from 0.64 to 0.80 and improve FID$_k$ from 24.08 to 17.59.
Without the plan, the Plan-Following Objective raises the positional energy to 0.74 but leaves the fluctuation (0.69) and FID$_k$ (23.50) nearly unchanged.
The objective alone therefore does not explain the improvement.
Together they reach 0.90 of the GT positional energy, 0.82 of its fluctuation and an FID$_k$ of 12.35 (\cref{tab:ablation}).
The plan gives every passage its own target, and the objective makes the generator reach it, so the two play complementary roles.
The plan-only model has lower FID$_g$ (10.74) and FSR (0.070) than the full model, but reaches only 0.66 of the GT positional energy.
A dance that moves less also skates less (\cref{sec:limitations}).
The amount of energy does not explain the improvement either.
Amplifying the plain baseline after generation to the positional energy of \method only moves FID$_k$ from 29.71 to 24.99 (\cref{sec:edit}).
GT plans lower FID$_k$ only further, from 12.35 to 10.13, so the sampled plans lose little against them.

\paragraph{Intervening on the allocation.}
\label{sec:plan_real}
Over 0.5\,s segments, the rotational energy of the output correlates with the sampled plan at 0.85--0.90, close to the 0.86--0.92 obtained with GT plans.
For a causal intervention, we fix the music and give the generator the plan of the time-reversed GT motion.
The positional-energy contour of the output then correlates at 0.77 with that of the reversed GT motion and at $-0.04$ with that of the original motion.
With the original GT plan, its correlation with the original motion is 0.80.
The output thus follows the reversed plan although the music is unchanged, and its positional energy and FSR change little.

\paragraph{Training through the Compatible-Root Layer.}
Removing the Compatible-Root Layer leaves the positional energy at 0.90 but raises FSR to 0.131 and FID$_g$ to 35.98 (\cref{tab:ablation}).
Applying the layer only at inference recovers part of this gap, and training through it further improves both, reaching FSR 0.084 and FID$_g$ 12.06.

\paragraph{Rotational versus positional plan.}
We also test a positional plan, which specifies positional instead of rotational energy.
It reaches 1.08 of the GT positional energy but has a worse FID$_k$ (19.79) and FSR (0.097) than ours.
Its weak point is the planner: its planned energy correlates with that of the GT plan at 0.41, against 0.65 for our rotational plan.
With GT plans, the two variants are close in FID$_k$/FID$_g$, at 10.40/10.19 for the positional plan and 10.13/9.80 for ours.
The positional variant still has a higher FSR (0.104 against 0.085) and a lower Div$_g$ (6.46 against 7.55; GT 7.54).

\begin{figure}[t]
\centering
\includegraphics[width=\columnwidth]{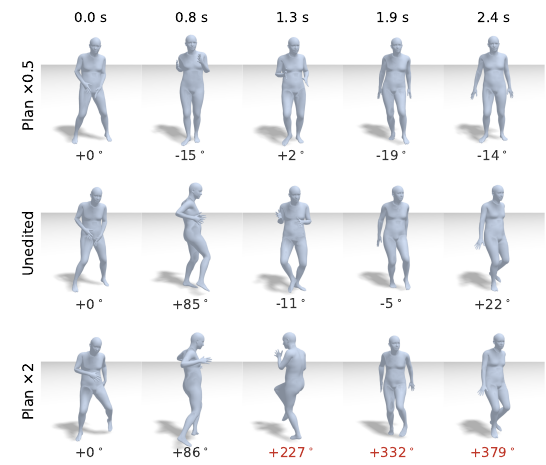}
\caption{\textbf{A plan edit changes the movement.} The same passage with the whole-body plan halved, unedited and doubled. Angles show the cumulative change of facing.}
\label{fig:edit_main}
\end{figure}

\subsection{Unified planning and editing}
\label{sec:edit}
\paragraph{Planning from music.}
We first check the plans that the planner samples from music without any request.
All experiments with our full model, with or without a budget request, use the same planner.
Its sampled plans differ from the GT plans by at most 0.14\,nats in mean log rotational energy per part.
Across the test set, the total rotational energy of a sampled plan correlates with that of the GT plan at 0.65.
When we swap the music but keep the genre label, this correlation falls to 0.05.
The correlation with the GT plan of the new music is then 0.53.

We compare budget requests and plan edits with the unedited output, which is generated from the sampled plan with the same music and generator seeds.
The requested factor multiplies a budget or the plan entries.
The realised factor is the energy of the edited part divided by its energy in the unedited output, both measured on the final motion and summed over the test set.
It is given in rotational energy unless stated otherwise.
\begin{table}[!ht]
\caption{Realised factors of budget requests, plan edits and CFG, relative to the unedited output, and the resulting FSR. Calibrated edits are labelled by their target factor.}
\label{tab:edit}
\centering\small\setlength{\tabcolsep}{3pt}
\begin{tabular}{l ccc}
\toprule
\multicolumn{4}{l}{\textit{A. Budget requests}}\\
\multicolumn{2}{l}{Budget request} & \multicolumn{2}{c}{Rot.\ energy}\\
\midrule
\multicolumn{2}{l}{Default part budgets} & \multicolumn{2}{c}{0.99--1.01}\\
\multicolumn{2}{l}{Whole-body budget $\times2$} & \multicolumn{2}{c}{1.67}\\
\multicolumn{2}{l}{Part budget $\times2$} & \multicolumn{2}{c}{1.67--1.75}\\
\multicolumn{2}{l}{Part budget $\times0.5$} & \multicolumn{2}{c}{0.54--0.56}\\
\multicolumn{2}{l}{Part budget $\times2$ in a 6\,s passage} & \multicolumn{2}{c}{1.68--1.77 inside}\\
 & & \multicolumn{2}{c}{1.00--1.01 outside}\\
\midrule
\multicolumn{4}{l}{\textit{B. Plan edits and CFG}}\\
Edit & Rot. energy & Pos. energy & FSR$\downarrow$\\
\midrule
None &1.00&1.00&0.084\\
Body $\times0.5$ &0.56&0.55&0.052\\
Body $\times1.41$ &1.30&1.33&0.108\\
Body $\times2$ &1.65&1.72&0.140\\
Legs $\times2$ &1.67&1.83&0.146\\
Arms $\times2$ &1.74&1.50&0.083\\
Torso $\times2$ &1.53&1.37&0.091\\
Body $\times2$, calibrated &1.86&1.97&0.158\\
Legs $\times2$, calibrated &1.87&2.07&0.169\\
Legs $\times0.5$, calibrated &0.47&0.41&0.047\\
Arms $\times2$, calibrated &1.95&1.65&0.082\\
Torso $\times2$, calibrated &1.85&1.60&0.096\\
CFG $w=2$ &1.08&1.13&0.124\\
CFG $w=3$ &1.34&1.43&0.201\\
\bottomrule
\end{tabular}
\end{table}
\paragraph{Completing coarse budgets.}
Whole-body and part budget requests provide no joint-level values (\cref{tab:edit}A).
When one part or one passage is requested, the other parts and the rest of the song retain their default budgets.
Requesting the default budgets leaves the energy unchanged.
Doubled and halved part budgets give realised factors of 1.67--1.75 and 0.54--0.56.
Doubling the whole-body budget adds more energy to the torso and arms than to the legs.
The projection meets feasible budgets in the plan within $10^{-4}$\,nats, so the deviations of the realised factors from the request arise in the generator.
A doubled leg budget reaches about the same factor as doubling the leg entries of the plan directly (1.70 against 1.67), at a lower FSR (0.131 against 0.146).

\paragraph{Plan edits.}
Whole-body and part edits change the energy in the requested direction, but by less than requested (\cref{tab:edit}).
The gap is regular: the realised factor is close to a power law in the requested factor, so it can be calibrated.
We fit the exponent per part on the test set over four factors and obtain 0.67--0.81.
For a target factor, a calibrated edit requests the factor given by the inverse of the power law.
With calibration, a target of 2 gives realised factors of 1.85--1.95, and a target of 0.5 gives 0.47--0.50 (\cref{tab:edit}).
For whole-body, leg and arm edits, at least 91\% of the generated dances fall within 20\% of the target, but only 51--52\% for the torso.
Plan edits can also shape the energy over time, as a crescendo, a decrescendo or a periodic pulse.
The rotational-energy contour of the output follows the requested one with correlations of 0.84--0.86 and slopes of 0.88--0.92, at FSR 0.085--0.089.
Single joints can be edited as well: doubling the plan entries of one joint gives realised factors of 1.19--1.83.
Edits can also affect other parts: doubling the leg plan raises the positional energy of the torso by 33\%.

\paragraph{The plan sets how much, the generator chooses how.}
A plan constrains the amount of movement, not the movement itself, so a changed plan can be realised by a different dance.
In real dance, an energetic passage is not a calm one at a larger amplitude.
Sorted by positional energy, the dancers turn at 49$^\circ$/s in the calmest third of the GT dances and at 71$^\circ$/s in the most energetic third.
Plan edits show the same relation: scaling the plan by 1, 1.41 and 2 gives turning speeds of 54, 61 and 68$^\circ$/s, against 61$^\circ$/s for GT on average.
In \cref{fig:edit_main}, the same passage faces forward with the halved plan, makes a partial turn with the unedited plan and a complete turn with the doubled plan.
Scaling the finished motion does not change the movement in this way.
To show this, we amplify the dynamic rotations of the plain baseline until its positional energy equals that of \method.
The rotation of every joint except the pelvis becomes $R'_j=P_j\mathrm{Exp}(\sqrt{s}\,\mathbf d_j)$, while the root translation and the pelvis orientation are kept.
This only improves FID$_k$ from 29.71 to 24.99 and raises FSR from 0.113 to 0.154, because the movement, the root path and the facing remain those of the calmer dance.

\paragraph{Energy and foot skating.}
\label{sec:coord_cost}
Within our full model, scaling the whole-body plan by 2 gives a realised factor of 1.65 at FSR 0.140.
CFG at $w{=}3$ gives 1.34 at FSR 0.201, so the plan adds more energy with less foot skating.
Scaling the plan by 1.41 gives about the same energy as CFG (1.30 against 1.34) at FSR 0.108 against 0.201.
We obtain 95\% intervals of the FSR differences by resampling the test songs 2,000 times.
Against CFG at $w{=}3$, the interval is $[-0.112,-0.072]$ for the plan scaled by 1.41 and $[-0.088,-0.027]$ for the plan scaled by 2.
We also compare the models with and without the Compatible-Root Layer under edits, at approximately matched realised factors in positional energy.
With a calibrated whole-body edit, the full model reaches 1.97 at FSR 0.158, and the model without the layer reaches 1.85 at FSR 0.209.
The interval of this FSR difference is $[-0.069,-0.036]$.

\subsection{User study}
\label{sec:user}
\label{sec:user_edit}
Forty participants judge pairs of same-music SMPL clips in two blocks (\cref{tab:user}).
The first block compares default generations for motion quality, music match and energy following.
Ours is preferred in 57--58\% of comparisons against FlowerDance, 71--73\% against MEGADance and 58--63\% against Lodge, and all nine preferences remain significant after Bonferroni correction.
The ground truth is still preferred to ours in 76--78\%.
The second block compares plan edits within one generator, with window, music and seed fixed.
The dance with the larger requested energy is seen to move more in 90\% of comparisons, and a crescendo is told apart from a decrescendo in 70\%.
Against CFG at $w{=}3$, which reaches about the same energy, the $1.41\times$ plan is chosen as more natural in 72\%.
\begin{table}[!ht]
\caption{User study results on the FineDance dataset.}
\label{tab:user}
\centering
\small
\setlength{\tabcolsep}{6pt}
\begin{tabular}{l ccc}
\toprule
\multicolumn{4}{l}{\textit{A. Default generation}}\\
\method vs. & Quality & Music & Energy \\
\midrule
FlowerDance~\cite{yang2025flowerdance} & 0.58 & 0.57 & 0.58 \\
MEGADance~\cite{yang2025megadance} & 0.71 & 0.73 & 0.72 \\
Lodge~\cite{li2024lodge} & 0.58 & 0.61 & 0.63 \\
Ground Truth & 0.24 & 0.23 & 0.23 \\
\midrule
\multicolumn{4}{l}{\textit{B. Plan edits}}\\
\multicolumn{3}{l}{Comparison: choice} & Fraction \\
\midrule
\multicolumn{3}{l}{Edit vs.\ unedited: larger request moves more} & 0.90 \\
\multicolumn{3}{l}{Crescendo vs.\ decrescendo: crescendo builds up} & 0.70 \\
\multicolumn{3}{l}{Plan $\times1.41$ vs.\ CFG $w{=}3$: plan more natural} & 0.72 \\
\bottomrule
\end{tabular}
\end{table}

\subsection{Limitations}
\label{sec:limitations}
Large whole-body and leg edits still increase foot skating.
FSR rises with positional energy in real dance, from 0.048 to 0.079 between the calmest and the most energetic third, but faster in ours, from 0.047 to 0.119.
In default generation, 85\% of the skating frames come from fast-moving feet on the floor, which the Compatible-Root Layer does not hold.
Edits are followed only approximately, and calibration still leaves the torso far from its target.

\section{Conclusion}
\label{sec:conclusion}
We presented \method, which decides the allocation of energy over the body and over time in an energy plan before generating the motion.
A unified planner samples the plan from the music or completes it from coarse budgets, and the generator realises it.
On FineDance, \method more than halves the kinetic FID of the best baseline.
Its dances reach 0.90 of the positional energy of real dance and 0.82 of its within-song fluctuation.
The plan can also be edited by body part and by passage.
In the tested settings, scaling up the plan adds energy with less foot skating than a larger CFG weight.

{
    \small
    \bibliographystyle{ieeenat_fullname}
    \bibliography{main}
}
\end{document}